\documentclass[aps,prb,nolongbibliography,notitlepage,twocolumn,superscriptaddress]{revtex4-2}

\usepackage{amsmath}
\usepackage{amssymb}
\usepackage{bm}
\usepackage{bbm}
\usepackage{booktabs}
\usepackage{hyperref}

\usepackage[dvipsnames]{xcolor}
\usepackage{braket}
\usepackage{graphicx}
\usepackage{enumerate}  
\usepackage{CJKutf8}

\usepackage{dsfont}
\usepackage{graphicx}
\usepackage{dcolumn}
\usepackage{bm}
\usepackage{hyperref}
\hypersetup{
colorlinks=true,
	linkcolor=nrppurple,
	citecolor=nrppurple,
	urlcolor=nrppurple,
}

\makeatletter \renewcommand\@make@capt@title[2]{%
\@ifx@empty\float@link{\@firstofone}{\expandafter\href\expandafter{\float@link}}%
\sffamily{\textbf{#1}}\@caption@fignum@sep#2 }
\usepackage{placeins} 

\begin{document}
\definecolor{nrppurple}{RGB}{128,0,128}

\title{Isospin-polarized Josephson junctions in bilayer graphene}

\author{Zihan Yan}
\thanks{These authors contributed equally to this work. \\ Email: zihanyan@g.harvard.edu, nponiatowski@g.harvard.edu}
\affiliation{Department of Physics, Harvard University, Cambridge, MA 02138, USA}
\author{Nicholas R. Poniatowski}
\thanks{These authors contributed equally to this work. \\ Email: zihanyan@g.harvard.edu, nponiatowski@g.harvard.edu}
\affiliation{Department of Physics, Harvard University, Cambridge, MA 02138, USA}
\author{Nadav Auerbach}
\affiliation{Department of Physics, Harvard University, Cambridge, MA 02138, USA}
\author{Yiran Zhang}
\affiliation{Department of Physics, Harvard University, Cambridge, MA 02138, USA}
\author{Kenji Watanabe}
\affiliation{Research Center for Electronic and Optical Materials, National Institute for Materials Science, Tsukuba, Japan}
\author{Takashi Taniguchi}
\affiliation{Research Center for Materials Nanoarchitectonics, National Institute for Materials Science, Tsukuba, Japan}

\author{Amir Yacoby}
\affiliation{Department of Physics, Harvard University, Cambridge, MA 02138, USA}
\affiliation{Harvard John A. Paulson School of Engineering and Applied Sciences, Harvard University, MA 02138, Cambridge, USA}
\date{\today}

\begin{abstract}

Inducing superconductivity into symmetry-breaking phases of matter enables the generation of unconventional pairing correlations that are challenging to realize intrinsically. In this work, we introduce isospin-symmetry breaking phases in graphene as a versatile platform for Josephson devices realizing unconventional pairing in a ballistic and electrostatically tunable setting. Using Josephson interferometry to probe the induced superconducting state, we identify an interaction-driven $\pi$ junction phase where pairing is spatially modulated by isospin order in bilayer graphene. These interferometry results imply that the underlying symmetry-breaking phase spontaneously breaks time reversal symmetry while hosting states in both valleys, constraining the symmetry of the isospin order parameter. This graphene-based platform subsumes a variety of phenomena across superconductor-semiconductor and superconductor-ferromagnet hybrid devices, and provides a promising route to engineer topological Josephson junctions enabled by intrinsic time-reversal symmetry breaking in an inherently clean material system.

\end{abstract}
\maketitle

Unconventional superconducting states that spontaneously break time-reversal or spin-rotation symmetries are among the most exotic phases of matter, hosting topological excitations \cite{Kitaev,Volovik1999ZeroModes,Ivanov2001NonAbelian,lsd,Volovik2009BoundaryModes,sauls1,sauls2,majorana-acoustics,majorana-acoustics2}, magnetic collective modes \cite{VollhardtWolfle1990,Leggett-rmp,Giannetta1980SquashingMode,surfacemodes}, and extreme responses to magnetic fields \cite{3hea,3hea1-2,ute2-1,ute2-2}. However, these phases are exceedingly rare in nature, with only a handful of material candidates \cite{Volovik2009TopologicalInvariant,upt3-1,upt3-2,upt3-3,Mizushima2016Review}. Instead, one can try to engineer these states by proximity-inducing superconducting correlations into other symmetry-breaking phases of correlated materials, yielding the same unconventional pairing correlations and topological properties in a hybrid system. This approach has been used to realize spin triplet \cite{bergeret-1,odd-triplet-rmp,lrt1,lrt2,lrt3,buzdin-rmp,eugene-sf} and spatially modulated pairing \cite{buzdin-rmp,eugene-sf,buzdin-sfs,pijj-1,pijj-2,pijj-3,pijj4,pijj-cpr} in superconductor-ferromagnet-superconductor (SFS) Josephson junctions (JJs), as well as in junctions made from strongly spin-orbit coupled \cite{hgte,hgte-2} and topological materials  \cite{jimmy,veldhorst,wte2jj}. Hybrid superconducting devices have also been extensively used to attempt to engineer topological superconducting states \cite{bert-prx,lsd,Ren-topojj,tjj-cm}, which are particularly elusive in bulk materials. However, all of these hybrid systems, ranging from SFS JJs to topological junctions, generally suffer from significant disorder, which suppresses unconventional pairing correlations that do not respect time-reversal symmetry \cite{anderson-thm} and, in particular, severely limits the ability to realize robust topological phases. 

Recently, flat bands in Bernal bilayer graphene (BLG) \cite{blg-sc,blg-mit} and multilayer rhombohedral graphene \cite{rg-magnets} have been found to host a variety of correlated and topological phases including magnetic phases that spontaneously break isospin symmetries, fractional Chern insulators \cite{rg-fci}, and intrinsic superconducting states \cite{blg-sc,rg-sc,rg-chiralsc}. In particular, the spin and valley degeneracies of graphene allow for a variety of distinct isospin symmetry breaking states which, when proximity-induced with superconductivity \cite{tbg-1,tbg-2,tbg-3,tbg-4}, can realize a new family of unconventional superconducting phases. Since these isospin symmetry-breaking phases are gate-controlled, the resulting unconventional pairing is tunable \textit{in-situ}. Crucially, BLG and multilayer rhombohedral graphene offer a fundamental advantage for realizing unconventional superconducting states, in that they are inherently clean and thus are uniquely compatible with supporting unconventional and topological pairing. 

\begin{figure}
    \centering
    \includegraphics[width=\linewidth]{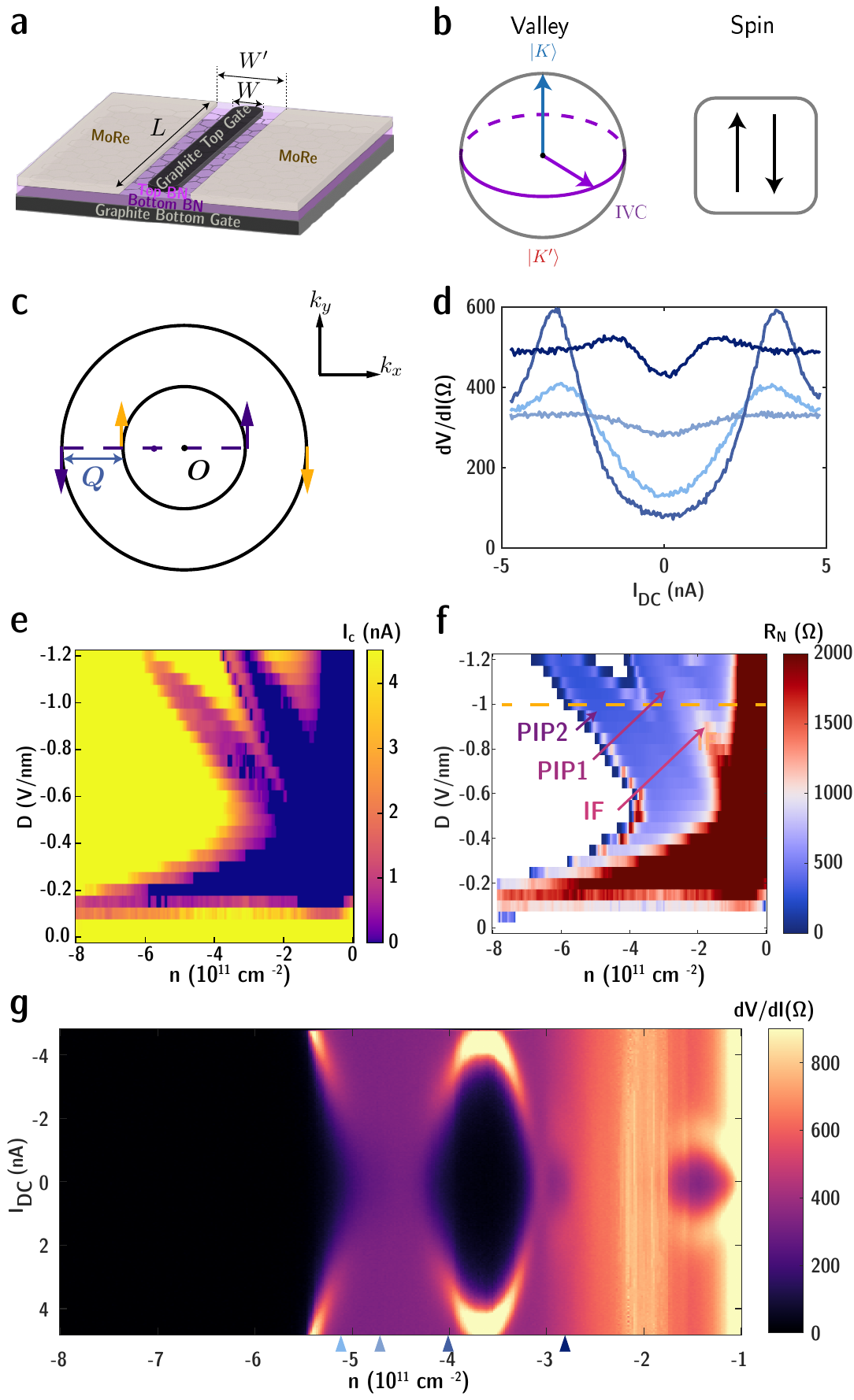}
    \caption{\textbf{Realization of isospin-polarized Josephson junction:} \textbf{a.} Illustration of the dual-gated Bernal BLG Josephson junction device. The hBN-encapsulated BLG is contacted by MoRe electrodes and controlled with top and bottom graphite gates. The junction length $L=2 \;\mu$m,  width $W = 300$ nm of the dual gated region, and separation $W' = 700$ nm between the MoRe electrodes are indicated. Positive displacement direction is defined as pointing from the bottom gate toward the top gate. \textbf{b.}
    Depiction of isospin flavors in BLG, consisting of valley and spin degrees of freedom. Valley order can be visualized on a Bloch sphere, with valley polarized states on the poles, while IVC states lie along the equator.   
    \textbf{c.} Illustration of pair momentum arising from Fermi surface splitting: pairing between a majority (spin down) and minority (spin up) Fermi surface leads to a pair momentum $Q$ set by the difference between the Fermi momenta of each band. 
    \textbf{d.} Linecuts of differential resistance vs. dc bias current for several carrier densities at $D = -1.0$ V/nm. From dark to light, the curves correspond to $n=-2.80 ,-4.00 ,-4.70 $ and $-5.10 \times 10^{11} \mathsf{cm^{-2}}$.
    \textbf{e.}
    Extracted critical current $I_c$ as a function of $n$ and ${D}$.
    \textbf{f.}
    Extracted normal state resistance ${R_N}$ as a function of ${n}$, ${D}$, with isospin-polarized states IF, PIP1, and PIP2 labeled.
    \textbf{g.} Differential resistance vs. bias current and carrier density at ${D=-1.0}$ V/nm, corresponding to the orange dashed line in panel \textbf{f}. Triangles mark densities of the correspondingly colored lines in panel \textbf{d}. }
    \label{fig1:phasediag}
\end{figure}

In this work, we establish symmetry breaking phases in bilayer graphene as a new platform for Josephson devices by integrating a high quality, dual-gated BLG stack into a Josephson junction with bulk superconducting (SC) leads. BLG is particularly advantageous for device integration, in that it is structurally stable and thus fabrication is highly reproducible. The hBN-encapsulated BLG stack is gated by a graphite back-gate and contacted by two molybdenum rhenium (MoRe) leads, spaced approximately 700 nm apart. The junction region is further gated by a narrow ($\sim$300 nm wide) graphite finger gate above the BLG, allowing for both the carrier density $n$ and vertical displacement field $D$ to be controlled, as illustrated in Fig. \ref{fig1:phasediag}a. Control over the displacement field is essential, as a large $D$ field serves to flatten the bands and induce Stoner transitions into itinerant isospin-polarized states that break time-reversal, spin, and/or valley rotation symmetries. A short single-gated region is present between the dual-gated BLG and the metallic SC contacts, which is heavily doped by the back gate and serves as a clean SC reservoir to efficiently proximitize the dual-gated region, while buffering it from the charge disorder of the bulk metallic leads.  

\begin{figure*}
    \centering
    \includegraphics[width=\linewidth]{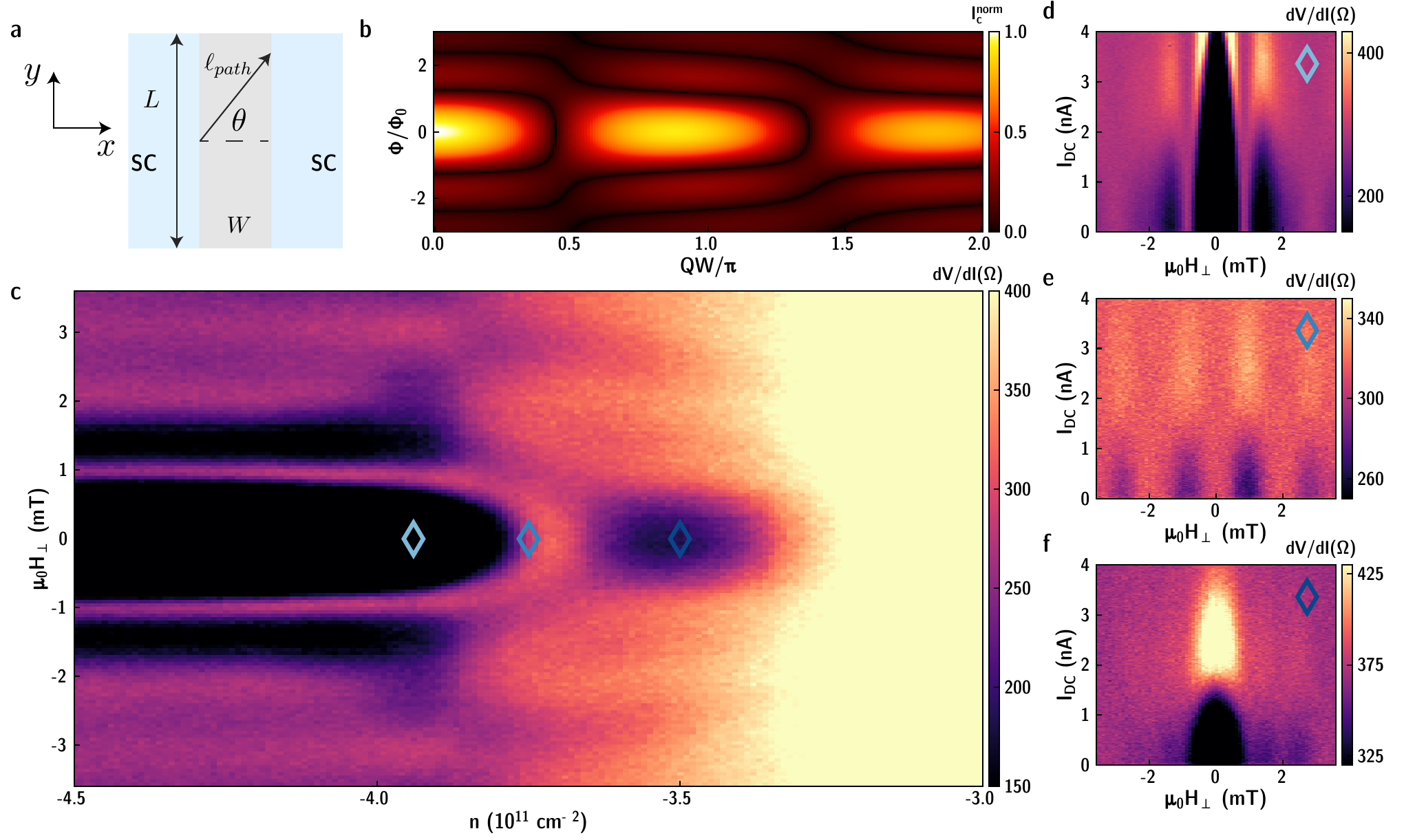}
    \caption{\textbf{Ballistic $0$-$\pi$ transition in PIP1:}
    \textbf{a.} Illustration of Cooper pair propagation across the junction at incident angle $\theta$.
\textbf{b.} Calculated evolution of interference pattern for PIP1 states as $QW$ is varied. Note that while the calculated $I_c$ is plotted here, in contrast to the measured zero-bias resistance, these quantities both display the same interference pattern due to the external flux. 
\textbf{c.} Differential resistance as a function of density $\mathsf{n}$ and out-of-plane magnetic field $\mathsf{\mu_0 H_{\perp}}$ at fixed $\mathsf{D=-1.20}$ V/nm across PIP1.
\textbf{d-f.} Representative Fraunhofer patterns measured at densities corresponding to diamonds in panel \textbf{c}. Density values are $n = -3.94 ,-3.75 ,$ and $-3.50 \times 10^{11} \,\mathsf{cm^{-2}}$.}

    \label{fig2:Fraunhofer}
\end{figure*}

Intrinsic BLG hosts several distinct isospin symmetry-breaking phases as a function of hole-doping and displacement field \cite{blg-sc,blg-mit}. At the lowest densities, there is a fully-polarized isospin ferromagnetic (IF) state where only a single flavor is occupied, i.e. there is only a single Fermi surface (FS) present. With doping, this crosses over to a partially isospin polarized (PIP) state labeled PIP1 with a single majority flavor coexisting with a minority flavor, corresponding to one large FS and one smaller FS. At higher densities, there is a partially isospin polarized two-flavor state labeled PIP2 with two large (majority) FS and two small (minority) FS. 

Owing to the spin and valley degeneracies of BLG, there is an array of possible isospin symmetry-breaking order parameters. In addition to the familiar spin-polarized ferromagnetic state (with both valleys occupied), we may also have valley-polarized magnets where both spin species are occupied but there is an imbalance in the valley population. Moreover, it is also possible to have intervalley coherent (IVC) phases, where electrons are polarized into a coherent superposition of the two valleys, as illustrated in Fig. \ref{fig1:phasediag}b. In BLG, the PIP2 phase is believed to be spin-polarized \cite{blg-sc} (note that here and throughout, we use `polarized' to describe the general case of partial flavor polarization, not necessarily full polarization), while the predicted candidate order in PIP1 is a spin-polarized IVC (SP-IVC) state \cite{schf}. In this work, we will focus on the Josephson response in the PIP1 phase. 

We first measure the two-terminal differential resistance of the device as a function of dc current bias, while varying $n$ and $D$ across the BLG phase diagram. Doing so, we can fit the current-voltage curves to extract the critical current $I_c$ and normal state resistance $R_N$ at each $(n,D)$ point \cite{ah-prl}. In some regions of the phase diagram, we observe a nonlinear IV curve with a non-vanishing zero-bias resistance, as shown in Fig. \ref{fig1:phasediag}d. This occurs in regions where the critical current is especially low, on the order of 1-2 nA, and thermal fluctuations can easily exceed the Josephson energy. We estimate the temperature of electrons in our BLG JJ to be 20-30 mK, so thermal noise can induce a zero-bias resistance that is a large fraction of the normal state resistance when the critical current is on the order of a few nA. In fact, our data is quantitatively captured by the full Ambegaokar-Halperin theory \cite{ah-prl} with a median effective electronic temperature of 25 mK over the phase diagram.  

The extracted critical current and normal state resistance across the phase diagram are shown in Fig. \ref{fig1:phasediag}e and \ref{fig1:phasediag}f. The map of $R_N$ reproduces the transport phase diagram of BLG, with resistive transitions signaling the IF, PIP1, and PIP2 phase boundaries. Surprisingly, we find that the critical current of the junction remains finite over almost the entirety of the phase diagram -- including into the isospin symmetry-breaking states. That is, both PIP1 and PIP2 can be proximitized by the superconducting contacts and support a supercurrent. 

In Fig. \ref{fig1:phasediag}g, we show the evolution of the IV curve as a function of carrier density at fixed $D = -1.0$ V/nm, cutting across the two isospin polarized states. We see that the fully-polarized IF state is highly resistive and does not support supercurrent. But, as the density is increased, populating the minority isospin flavors and reducing the degree of isospin polarization, the system opens a pocket of weak supercurrent on the edge of the PIP1 phase around $n = -2.9 \times10^{11}$ cm$^{-2}$, before the system re-enters a fully symmetric, unpolarized phase around $n = -3.2\times 10^{11}$ cm$^{-2}$. Similarly, the PIP2 phase also supports supercurrent on its high-density, low-polarization edge. Thus, in both partially-polarized states we are able to realize isospin-polarized JJ's where induced superconductivity coexists with isospin order. 

We can qualitatively understand where induced superconductivity should appear by noting that the bulk SC leads inject time-reversed Cooper pairs with opposite momenta and spin. In BLG, states with opposite crystal momenta belong to different valleys, so an injected pair from the bulk SC necessarily converts into a pair in BLG composed of electrons with different isospin flavors, e.g. spin up in the $K$ valley paired with spin down in the $K'$ valley. We can then leverage this structure to use the Josephson response, reflecting the selection rule of how a time-reversed pair couples to the phase in BLG, as a probe of the underlying isospin order.   

\begin{figure}
    \centering
    \includegraphics[width=\linewidth]{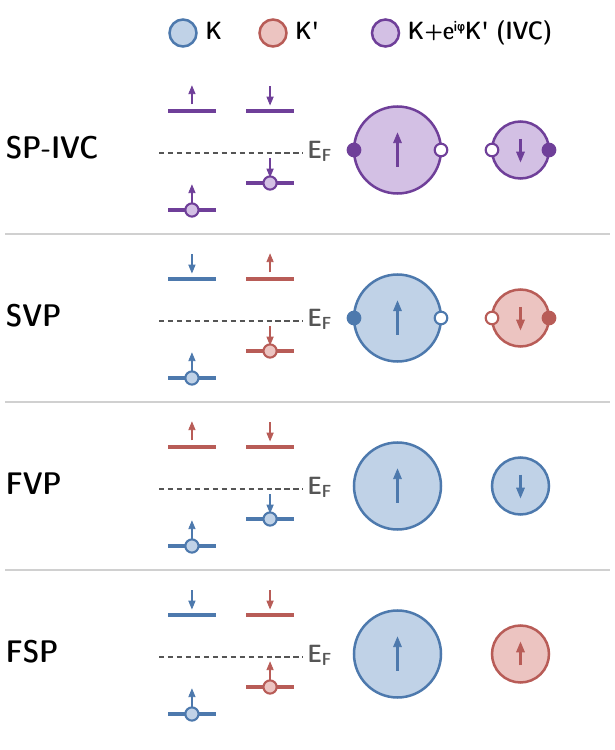}
    \caption{\textbf{Isospin orders and time-reversed pairing:}
Energy level diagrams, showing occupied isospin flavors (left), and corresponding majority and minority Fermi surfaces (right) for several possible PIP1 isospin order parameters. From top to bottom, the order parameters are spin-polarized IVC (SP-IVC), partially spin-valley polarized (SVP), fully valley polarized (FVP) and partially spin-polarized, and fully spin polarized (FSP) and partially valley polarized. The first two states are compatible with nearly time-reversed Cooper pairing, with the filled and empty circles representing  pair states on the Fermi surfaces with a total momentum $Q$ that is only slightly shifted from zero, while the last two are incompatible. }
    \label{fig3:FS}
\end{figure}

To investigate the nature of the induced pairing in our BLG JJ, we employ Josephson interferometry, measuring the junction's response to a magnetic flux applied via an out-of-plane field $\mu_0 H_\perp$. The resulting quantum interference pattern encodes the spatial distribution of the supercurrent, and can reveal signatures of unconventional pairing \cite{0pi-jj1,0pi-jj2, htc-1,htc-2,htc-3,hgte,hgte-2}. Moreover, leveraging the gate tunability of BLG, we can map the evolution of this interference pattern as we vary the strength of the isospin-symmetry breaking order parameter by gating into or out of the polarized state. 

In a partially-polarized phase, if the pair states belong to Fermi surfaces (FS) with different Fermi momenta due to the spontaneous isospin symmetry-breaking, the pair acquires a center-of-mass momentum $Q$ set by the isospin splitting, illustrated in Fig. \ref{fig1:phasediag}c, and the pair amplitude becomes spatially modulated between the two superconducting leads. Physically, in the familiar case of a spin-polarized, ferromagnetic JJ, this spatial oscillation results because the exchange field of the ferromagnet mixes the injected spin-singlet pair with the $m = 0$ triplet (where $m$ is the quantum number representing the pair spin projection along the axis of the exchange field), with the relative weight of the two channels oscillating as the pair propagates. Since the SC leads of the junction can only accept singlet pairs, the critical current of the junction vanishes if the spacing $W$ between the two SC leads coincides with a node of the singlet weight. If one then makes the exchange, and thus $Q$, slightly larger beyond this point, the critical current re-enters and becomes finite again, albeit reversed with $I_c < 0$ signaling a ground state phase difference of $\pi$ across the junction \cite{buzdin-sfs,buzdin-rmp,cpr-rmp,pijj-1,pijj-2,pijj-3,pijj-cpr}. 

In a ballistic system, the $0$-$\pi$ transition is enriched by the fact that different pair trajectories across the junction accumulate different exchange phases proportional to their path length. That is, pairs on large-angle trajectories spend more time in the junction, and thus accumulate a greater relative phase, compared to pairs on head-on trajectories, as shown in Fig. \ref{fig2:Fraunhofer}a. Thus, large-angle trajectories with longer path lengths become $\pi$-like, carrying a reversed supercurrent, before small-angle ones. The total current is given by the sum of all trajectories, so as $QW$ is increased, approaching the global $0$-$\pi$ transition, the weight of $\pi$-like trajectories continuously increases, leading to a broadened $0$-$\pi$ transition which manifests in the evolution of the interference pattern as $QW$ is varied since $0$-like and $\pi$-like trajectories contribute to the current with opposite sign. We can calculate the complete evolution of the interference pattern as the pair momentum is varied (see Supplemental Information), as was done for the case of a single-valley ferromagnet in Ref. \onlinecite{hgte}. As shown in Fig. \ref{fig2:Fraunhofer}b, when the $0$-$\pi$ transition is approached at $QW \approx \pi/2$, the outer lobes of the interference pattern converge to the center lobe of the next period, going through a finely-tuned point where the zero-flux critical current in the central lobe vanishes.

\begin{figure*}
    \centering
    \includegraphics[width=\linewidth]{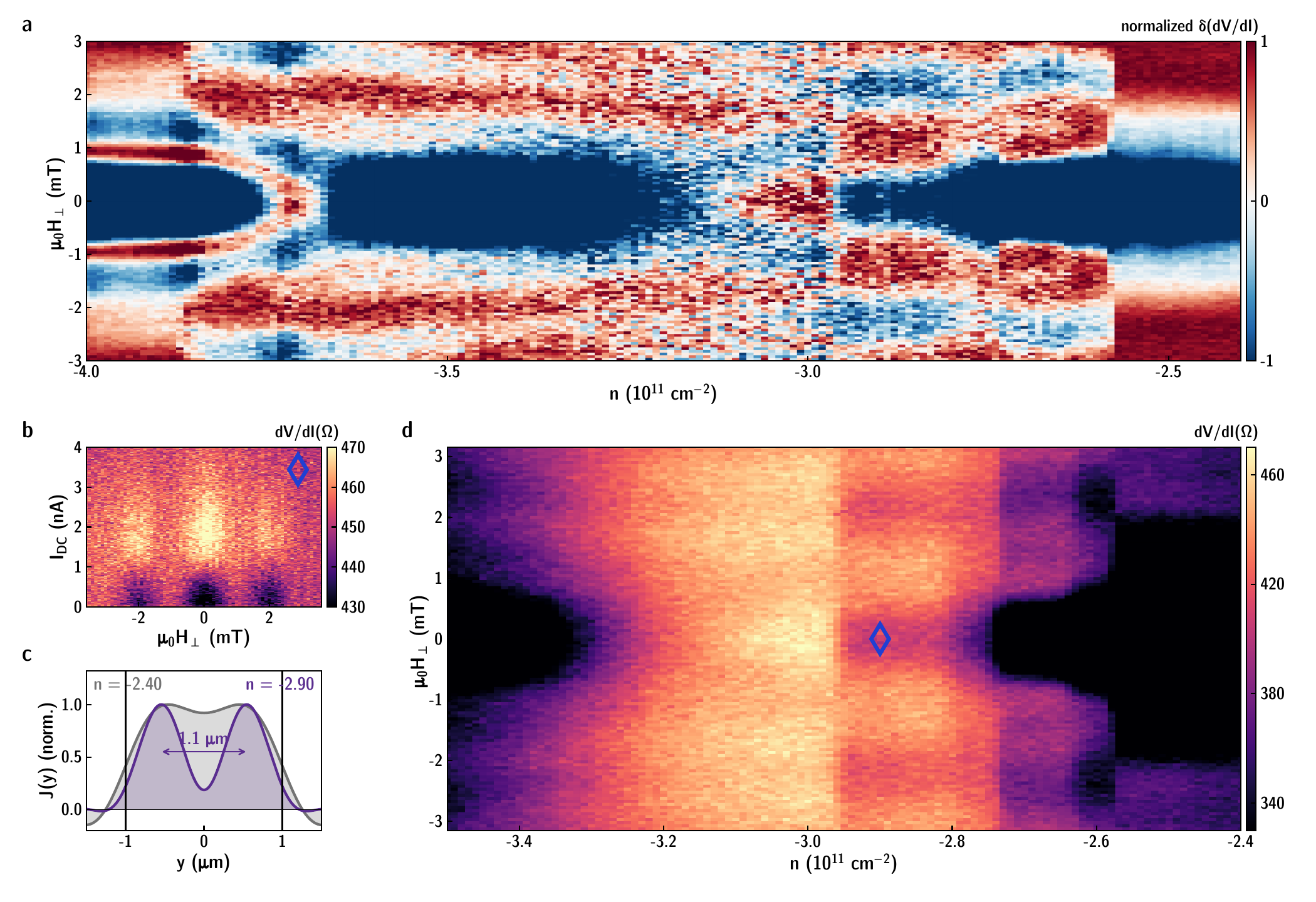}
    \caption{\textbf{Phase shift and edge transport in PIP1:}
\textbf{a.} Normalized $\delta (dV/dI)$ versus $n$ and $\mu_0H_\perp$ across PIP1 at
$D=-1.20$ V/nm, with the median over field subtracted at each density and the
deviation normalized to the peak value.
\textbf{b.} Fraunhofer pattern measured at density $n = -2.90\times 10^{11}\, \mathsf{cm^{-2}}$ corresponding to diamond in panel \textbf{d}.
\textbf{c.} Supercurrent density $J(y)$ along the interface reconstructed from the interference patterns at $n=-2.40$ and $-2.90\times10^{11}$~cm$^{-2}$ by Dynes-Fulton inversion of the extracted $I_c$ (see Supplemental Information). Vertical lines mark the ends of the 2~$\mu$m lead. At $n=-2.90 \times10^{11}$~cm$^{-2}$ the current is carried by two in-phase regions $1.1~\mu$m apart. \textbf{d.} Differential resistance as a function of density $\mathsf{n}$ and out-of-plane magnetic field $\mathsf{\mu_0 H_{\perp}}$ at fixed $\mathsf{D=-1.20}$ V/nm across the low-density side of PIP1.}
    \label{fig3:nB}
\end{figure*}

To efficiently assess the structure of the interference pattern, we measure the zero-bias differential resistance (low resistance corresponds to finite $I_c$, while high resistance corresponds to nodes) as a function of carrier density and out-of-plane flux. We begin by studying the PIP1 phase at fixed $D = -1.2$ V/nm. In Fig. \ref{fig2:Fraunhofer}c, we see that the lobe merging behavior characteristic of a ballistic $0$-$\pi$ transition occurs on the high density (low polarization) edge of the PIP1 state. This suggests that, starting from the symmetric state at high density which is naturally a $0$-junction, as the isospin order onsets, $Q$ increases and the system enters into a $\pi$-junction phase in PIP1. Several full $I_c(\mu_0 H_\perp)$ patterns are shown across the transition in Fig. \ref{fig2:Fraunhofer}d-f, illustrating the evolution from a conventional interference pattern to an anomalous pattern with a missing center lobe at the $0$-$\pi$ transition. Note that the interference pattern is only anomalous at the $0$-$\pi$ transition: once the junction is deep into the $\pi$ phase, the interference pattern returns to a conventional Fraunhofer pattern with a critical current maximum at zero applied field. Thus, we have identified a $\pi$-junction phase generated by spontaneous isospin-symmetry breaking in BLG.

Our Josephson interferometry measurements constrain the symmetry of the isospin order parameter of the PIP1 phase. Previous quantum oscillations experiments \cite{blg-sc} established that this phase has one majority and one minority Fermi surface, but could not identify which isospin flavors populate these Fermi surfaces. There are numerous possible order parameters for this state, several of which are illustrated in Fig. \ref{fig3:FS}, that can be distinguished by their coupling to a time-reversed pair, i.e. their ability to support supercurrent. First, our observation of $0$-$\pi$ oscillations implies that PIP1 spontaneously breaks time reversal symmetry. The persistence of supercurrent into PIP1 excludes a fully valley polarized (FVP) state, which can only form intravalley pairs with an atomic scale momentum $\sim 2K$ that would lead to rapid dephasing and suppression of the supercurrent. That is, PIP1 must have occupied states in both valleys. 

 As illustrated in Fig. \ref{fig3:FS}, the order parameters compatible with our interferometry results are either a spin-polarized IVC (SP-IVC) phase or a partially spin-valley polarized (SVP) phase with an Ising-like texture where the occupied majority and minority flavors are $(K,\uparrow)$ and $(K',\downarrow)$. Both of these states break time-reversal symmetry, hosting two non-degenerate Fermi surfaces, while supporting pairing between nearly time-reversed states with a small (non-lattice scale) center of mass momentum $Q$. In principle, a fully spin-polarized (FSP) state, which undergoes $0$-$\pi$ oscillations due to a partial valley polarization, could also be a possible, albeit exotic, order parameter for this state if there is an efficient mechanism, e.g. interfacial spin-orbit coupling, to convert spin singlet pairs to spin triplets at the graphene-superconductor contacts. However, without needing to invoke additional spin non-conserving processes our data is naturally explained by a conventional spin singlet-triplet $0$-$\pi$ oscillation, and thus we expect the spin singlet SP-IVC or SVP states to be more likely candidates. This wide variety of possible isospin order parameters, and their distinct associated Josephson responses, underscores the breadth of possible superconducting states that can be induced in this graphene-based platform.

 So far, we have focused on the transition into PIP1 from its high density edge. We can also study the transition from the low density side, although it is obscured by a large background resistance. By subtracting the median resistance and normalizing by its peak value at each density, we can remove this background as shown in Fig. \ref{fig3:nB}a. Here, we see a lobe merging feature as PIP1 is entered from the high density side, as in Fig. \ref{fig2:Fraunhofer}c, and also its mirror image of a lobe splitting as the density is lowered out of PIP1, and the pair momentum is reduced. This reflects the non-monotonic evolution of the pair momentum $Q$ induced by the isospin-split Fermi surfaces, increasing as the polarized phase is entered, and then decreasing as the polarization is decreased and the phase is exited. Thus, we see a $0$-$\pi$ transition on both sides of PIP1, consistent with the interior of PIP1 being a $\pi$ junction phase. 

As the center lobe of the $\pi$ junction in PIP1 splits and fans out to finite flux with decreasing density, seemingly approaching a $0$ junction, it is interrupted by a series of sharp discontinuities in the zero bias resistance, seen clearly in the raw differential resistance plotted in Fig. \ref{fig3:nB}d. As these features do not respond to the applied flux (i.e. they appear as sharp vertical lines in Fig. \ref{fig3:nB}d), we attribute them to intrinsic transitions of the isospin-polarized BLG which disperse with density and displacement field (see Supplemental Information), likely reflecting fine structure in the polarized phase such as the appearance of sub-dominant order parameter components. While these subtle transitions were previously observed in transport studies \cite{blg-sc,blg-soc}, we speculate that the coupling to SC leads enhances the contrast of these features, as the onset of sub-dominant order parameters (e.g. valley polarization) incompatible with singlet pairing can have an amplified effect on the measured zero-bias resistance. Thus, Josephson interference can both constrain the symmetry of isospin polarized phases as well as reveal other subtle sub-dominant orders.

At the first sharp transition, the lobe-merging feature sharply resets to an interference pattern with a resistance minimum at zero flux, as clearly seen in the sign reversal of the center lobe contrast in Fig. \ref{fig3:nB}a. That is, the isospin transition abruptly winds the pair momentum $Q$ deep into either a $0$ or $\pi$ state. However, the odd lobes of the interference pattern are missing in this phase, as shown in the full $I_c(\mu_0 H_\perp)$ map in Fig. \ref{fig3:nB}b, where we also see that the center and subsequent lobes all have roughly equal heights. These two features both suggest a non-uniform current distribution, with supercurrent transport occurring predominantly along the edges of the sample \cite{Baxevanis2015,hgte-2}. Assuming a simplified model treating the junction as effectively one-dimensional, with all trajectories normal to the graphene-superconductor interfaces, we can make these qualitative considerations more precise by performing a Dynes-Fulton inversion of the interference pattern to reconstruct the real-space supercurrent profile $J(y)$ across the length of the junction \cite{Dynes1971,Baxevanis2015,allen-gjj,hgte-2}. This is presented in Fig. \ref{fig3:nB}c, where we see that the Dynes-Fulton procedure also suggests that supercurrent is primarily transported along the edges of the BLG sample. The microscopic origin of these edge currents and their connection to the underlying isospin order is an open theoretical question, while their detection here further illustrates the discriminating power of Josephson interferometry as a tool to probe isospin-symmetry breaking phases. 

Having demonstrated a variety of unconventional Josephson responses, including finite-momentum pairing and continuous $0$-$\pi$ transitions, in different phases of a single gate-controlled device, graphene-based JJ's provide a unifying platform to realize a wide array of disparate Josephson phenomena in a single materials platform as well as providing a new lens to understand isospin-polarized ground states. Going forward, it will be of great interest to further explore this platform with other rhombohedral graphene systems including BLG with proximity-induced spin-orbit coupling from a transition metal dichalcogenide substrate \cite{blg-soc}, and rhombohedral multilayer graphene, each of which host a different collection of correlated isospin-symmetry breaking phases \cite{rg-magnets,rg-soc}, in addition to topological \cite{rg-fci,rg-soc2} and intrinsic superconducting states \cite{rg-chiralsc}, enabling an even wider variety of Josephson responses. 

Finally, having demonstrated the ability to realize isospin-polarized JJs in BLG, this platform represents an attractive route to realize topological JJs \cite{bert-prx,Ren-topojj}, being inherently clean and offering gate-tunable control over the topological phase. As Rashba spin-orbit coupling is generally present due to broken inversion symmetry at the superconducting contacts \cite{Edelstein,Edelstein2,TakeiGalitski} (which are often heavy metals with strong spin-orbit interactions, such as the MoRe in our device), and can be further enhanced in the bulk of the junction via proximity to a transition metal dichalcogenide substrate \cite{blg-soc}, this system has all of the necessary ingredients to realize a topological JJ, as recently proposed in Ref. \onlinecite{gatedefinedjj}.

This is made particularly promising by our observation of robust supercurrent in the single-majority flavor PIP1 state, where spontaneous isospin symmetry-breaking removes valley degeneracy \cite{gatedefinedjj,gatedefinedjj-2}, as well as intrinsically breaking time-reversal symmetry, eschewing the need for an externally applied magnetic field and providing a large intrinsic energy scale to set the topological gap.

\begin{acknowledgments}
The authors thank Bertrand Halperin for fruitful discussions about this work and for feedback on the manuscript, as well as Nigel Cooper, Jonathan Curtis, and Jason Robinson for discussions relating to this work. The authors also thank Seung Hwan Lee, Thomas Werkmeister, and Isabelle Phinney for helpful advice on device fabrication.
The experimental work is supported by the Army Research Office under Award No. W911NF-21-2-0147, the Air Force Office of Scientific Research under Award No. FA9550-23-1-0636 (supporting Z.Y., N.R.P., and A.Y.) and FA9550-23-1-0526 (for cryogenic instrumentation) as well as Army Research Office Award No. W911NF-21-2-0147. Device fabrication was performed at the Center for Nanoscale Systems at Harvard, supported in part by an NSF NNIN
award ECS-00335765. N.R.P. is supported by the LPS-NSA Quantum Collaboratory as a National Quantum Fellow. A.Y. is partly supported by the Gordon and Betty Moore Foundation through Grant GBMF 12762. 
\end{acknowledgments}

\section*{Author contributions}
Z.Y. and N.R.P. performed the measurements and analyzed the data with assistance from N.A. and Y.Z. Z.Y. fabricated the BLG device. K.W. and T.T. provided the hBN crystals. A.Y. oversaw the project. 

\section*{Competing interests}
The authors declare no competing interests. 

\section*{Data availability}
The data supporting the findings of this study are available upon request.

\bibliography{refs}

\end{document}


\definecolor{nrppurple}{RGB}{128,0,128}

\preprint{APS/123-QED}

\title{Supplemental information for ``Isospin-polarized Josephson junctions in bilayer graphene''}

\author{Zihan Yan}
\thanks{These authors contributed equally to this work. \\ Email: zihanyan@g.harvard.edu, nponiatowski@g.harvard.edu}
\affiliation{Department of Physics, Harvard University, Cambridge, MA 02138, USA}
\author{Nicholas R. Poniatowski}
\thanks{These authors contributed equally to this work. \\ Email: zihanyan@g.harvard.edu, nponiatowski@g.harvard.edu}
\affiliation{Department of Physics, Harvard University, Cambridge, MA 02138, USA}
\author{Nadav Auerbach}
\affiliation{Department of Physics, Harvard University, Cambridge, MA 02138, USA}
\author{Yiran Zhang}
\affiliation{Department of Physics, Harvard University, Cambridge, MA 02138, USA}
\author{Kenji Watanabe}
\affiliation{Research Center for Electronic and Optical Materials, National Institute for Materials Science, Tsukuba, Japan}
\author{Takashi Taniguchi}
\affiliation{Research Center for Materials Nanoarchitectonics, National Institute for Materials Science, Tsukuba, Japan}
\author{Amir Yacoby}
\affiliation{Department of Physics, Harvard University, Cambridge, MA 02138, USA}
\affiliation{Harvard John A. Paulson School of Engineering and Applied Sciences, Harvard University, MA 02138, Cambridge, USA}
\date{\today}

\date{\today}

\maketitle


\section{Device Fabrication}
Bilayer graphene Josephson junction devices were assembled by standard dry transfer using a PC/PDMS stamp. The heterostructure consisted of, from top to bottom, an hBN capping layer ($\sim 30 \ \mathrm{nm}$), a graphite top gate, a top hBN gate dielectric ($\sim 30\  \mathrm{nm}$), Bernal bilayer graphene, a bottom hBN dielectric ($\sim 60\ \mathrm{nm}$) and a graphite bottom gate. After assembly, the stack was released onto a Si/SiO2 substrate at 180 $\mathrm{^\circ C}$ and the PC was removed by solvent cleaning. The top-gate geometry was defined by selective SF6 reactive ion etching (RIE) followed by O2 plasma, stopping on the top hBN dielectric. The superconducting contacts were formed after a controlled CHF3/Ar/O2 partial etch, which etched through the BLG while leaving the bottom hBN intact, followed by sputter deposition of $\sim 100 \ \mathrm{nm}$ thick MoRe electrodes. The final device geometry was defined by a second CHF3/Ar/O2 RIE step. 

Note that the MoRe leads are electron-like, while we will primarily be interested in hole-doped phases of BLG. The contacts are then prone to the formation of $pn$ junctions, a well-known issue in graphene JJs \cite{gleb-gjj,vds-gjj,allen-gjj}. These effects are minimized in the electron-doped, positive $D$ and hole-doped, negative $D$ quadrants of the phase diagram, which we restrict ourselves to throughout. 

\begin{figure}
    \centering
    \includegraphics[width=\linewidth]{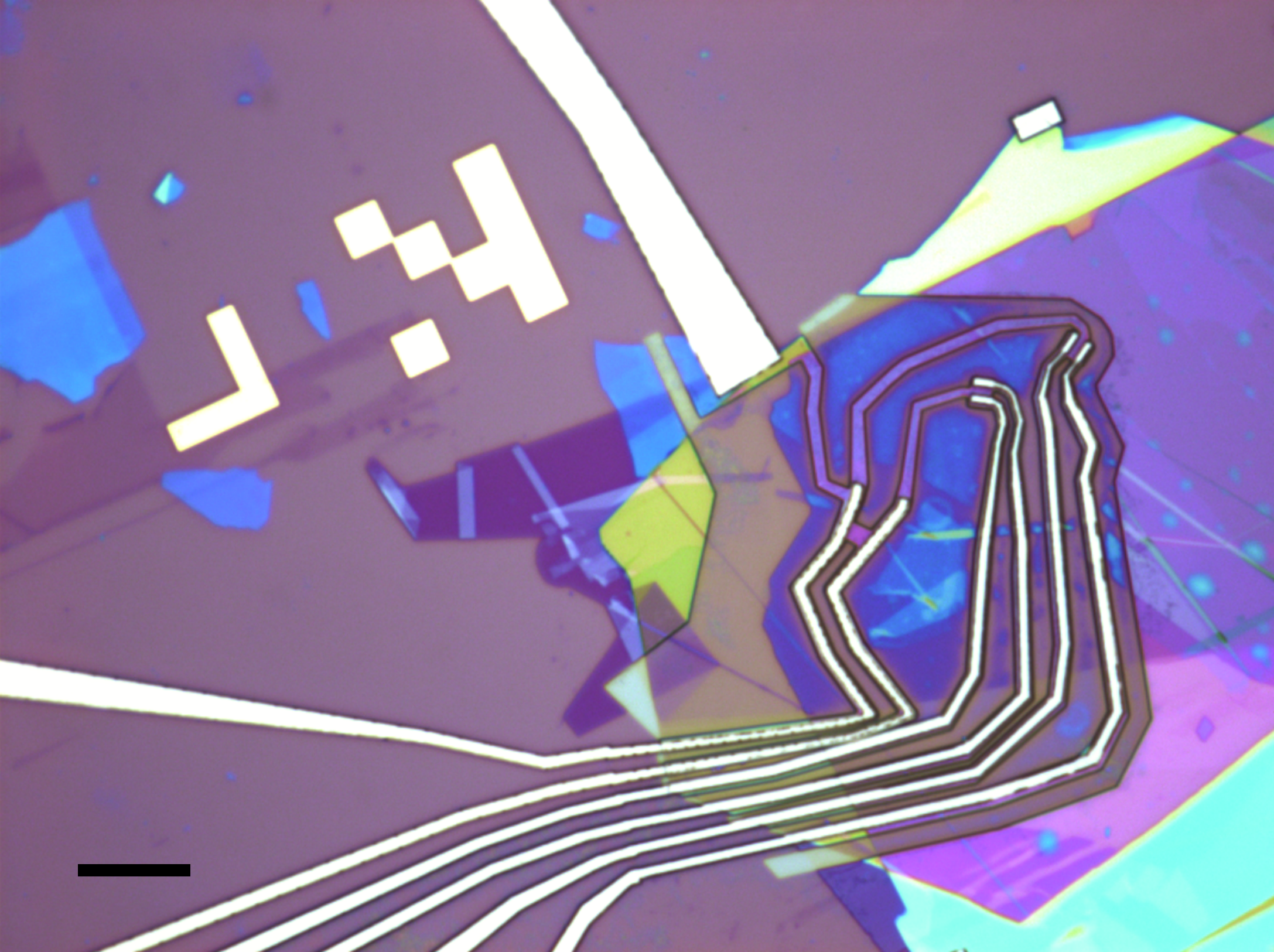}
    \caption{Optical image of the device. Scale bar, 10 $\mathrm{\mu m}$.}
    \label{figS1:devg_eom}
\end{figure}

\section{$n-D$ conversion}
The carrier density $n$ and displacement field $D$ are controlled by the top gate and back gate voltages. We convert from the applied gate voltages $(V_{TG},V_{BG})$ to $(n,D)$ using a parallel-plate capacitor model,
\begin{align}
n=\frac{C_{\mathrm{BG}}(V_{\mathrm{BG}}-V_{\mathrm{BG}}^0)+C_{\mathrm{TG}}(V_{\mathrm{TG}}-V_{\mathrm{TG}}^0)}{e} \, , \\
D=\frac{C_{\mathrm{BG}}(V_{\mathrm{BG}}-V_{\mathrm{BG}}^0)-C_{\mathrm{TG}}(V_{\mathrm{TG}}-V_{\mathrm{TG}}^0)}{2\epsilon_0}  \, .
\end{align}
Note that we define a positive displacement field as pointing from the bottom to the top of the stack.

We first estimate the gate capacitances from the hBN thicknesses, and then extract the capacitance ratio by tracking the Dirac point across a $V_{\mathrm{TG}}-V_{\mathrm{BG}}$ map. With this technique, there is a possible uncertainty in the overall capacitance scale, which could rescale the precise reported values of $n$ and $D$ but does not affect the assignment of symmetry-breaking features.

\section{Measurement setup}
All experiments are performed in a dilution refrigerator at its base temperature of 12 mK. On account of the small critical current and well-known challenges of efficiently thermalizing graphene devices, great care is taken to control the electromagnetic environment of the device. The sample is symmetrically current-biased with an ac excitation of 400 pA, and the differential voltage across the device is measured with a Stanford Research SR860 lock-in amplifier through a Basel Precision Instruments voltage preamplifier. Gate voltages are supplied by Yokogawa GS200 sources, with low-frequency RC and $\pi$ filters at room temperature. 

Inside the cryostat, all measurement lines are filtered and thermalized with silver epoxy filters from Basel Precision Instruments on the 4K and mixing chamber plates, and further filtered with low-frequency RC and $\pi$ filters on the mixing chamber plate. The sample is mounted inside the bore of a superconducting vector magnet in a shielded copper box that is well-thermalized to the mixing chamber plate. To minimize heating due to stray radiation from higher stages of the refrigerator, the measurement lines are continuously shielded inside the cryostat and the interior of the sample space is coated with infrared absorbing paint \cite{ir-paint}. 

\begin{figure}
    \centering
    \includegraphics[width=0.9\linewidth]{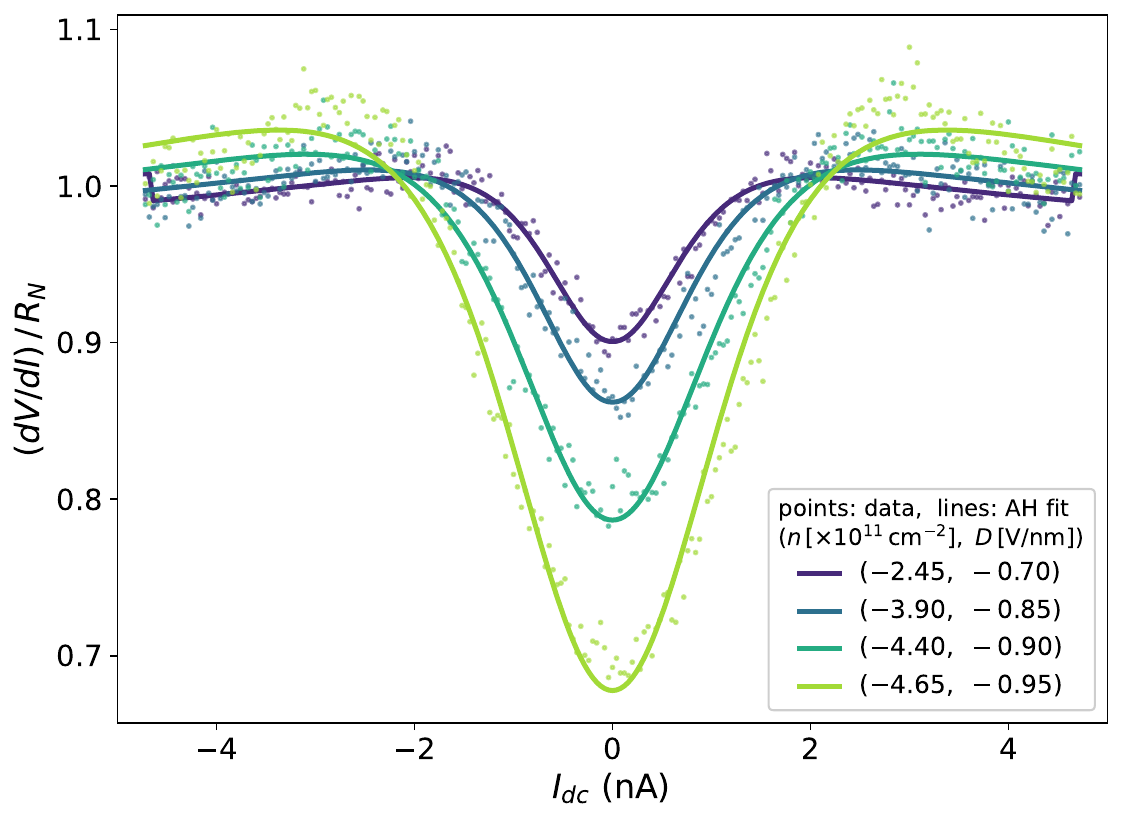}
    \caption{Representative Ambegaokar-Halperin fits of critical current in regions of weak supercurrent.}
    \label{fig:ah}
\end{figure}

To characterize this system, we have performed Coulomb blockade thermometry with an aluminum single electron transistor, where we found an electron temperature of 15 mK at a cryostat (phonon) temperature of 12 mK. This gives a quantitative measurement of the electron temperature in the aluminum island, but is most likely an underestimate of the electron temperature of a graphene device measured in the same configuration. The electron temperature in our graphene device can also be directly estimated by fitting the measured current-voltage curves to the Ambegaokar-Halperin theory \cite{ah-prl} for a Josephson junction in the presence of thermal fluctuations. This faithfully captures our data, in particular in the weak supercurrent regime shown in Fig. \ref{fig:ah}, and is used to extract the plotted phase diagrams of $I_c$ and $R_N$ in Fig. 1 of the main text. In addition, the fits yield the effective electronic temperature, which ranges from 10-50 mK across phase space, with a global median effective temperature of 25 mK. 

\section{Additional interference patterns}

\begin{figure}
    \centering
    \includegraphics[width=\linewidth]{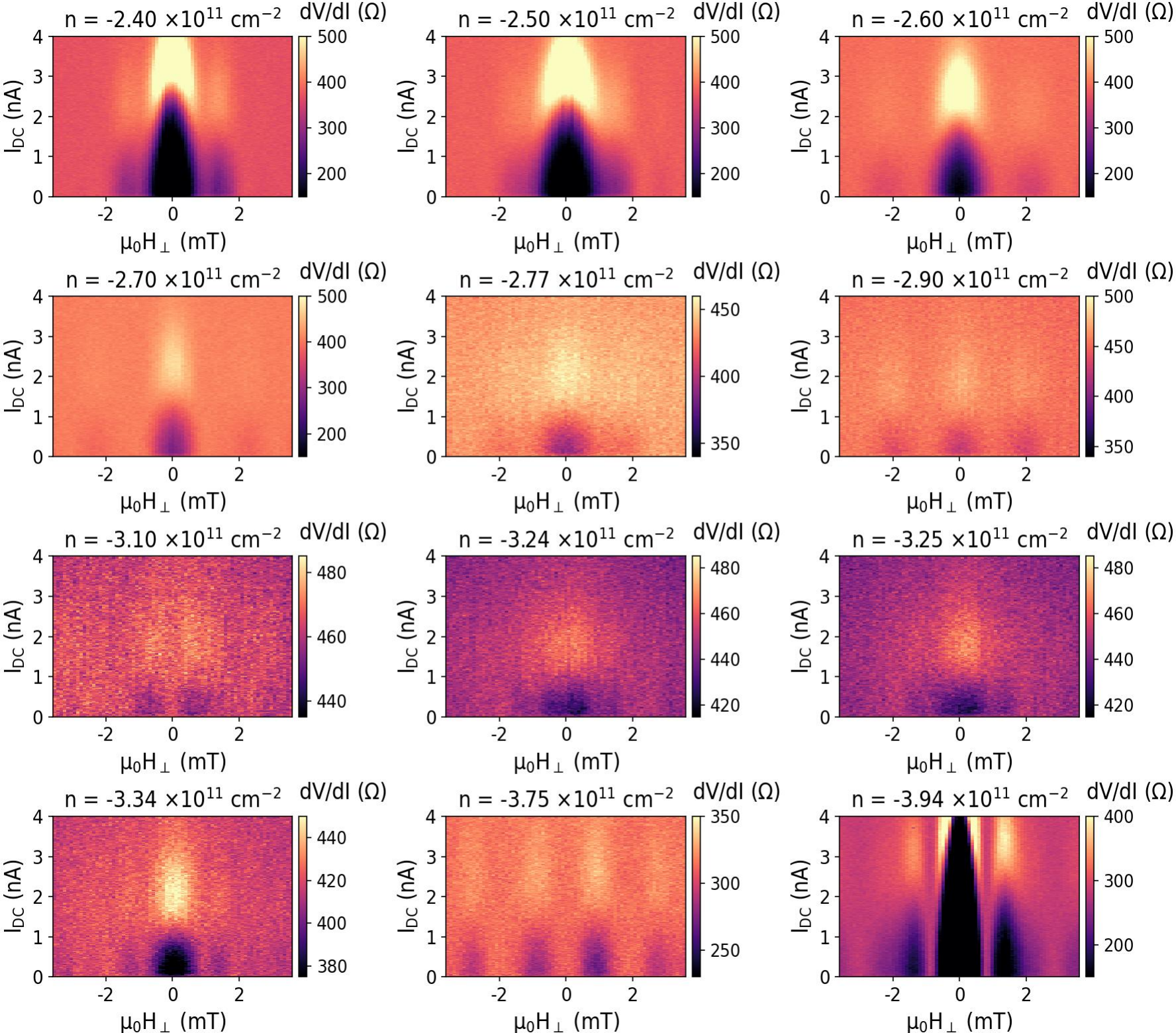}
    \caption{Additional Josephson interference patterns at $D=-1.2$ V/nm.}
    \label{figS2:1P2}
\end{figure}

\begin{figure}
    \centering
    \includegraphics[width=\linewidth]{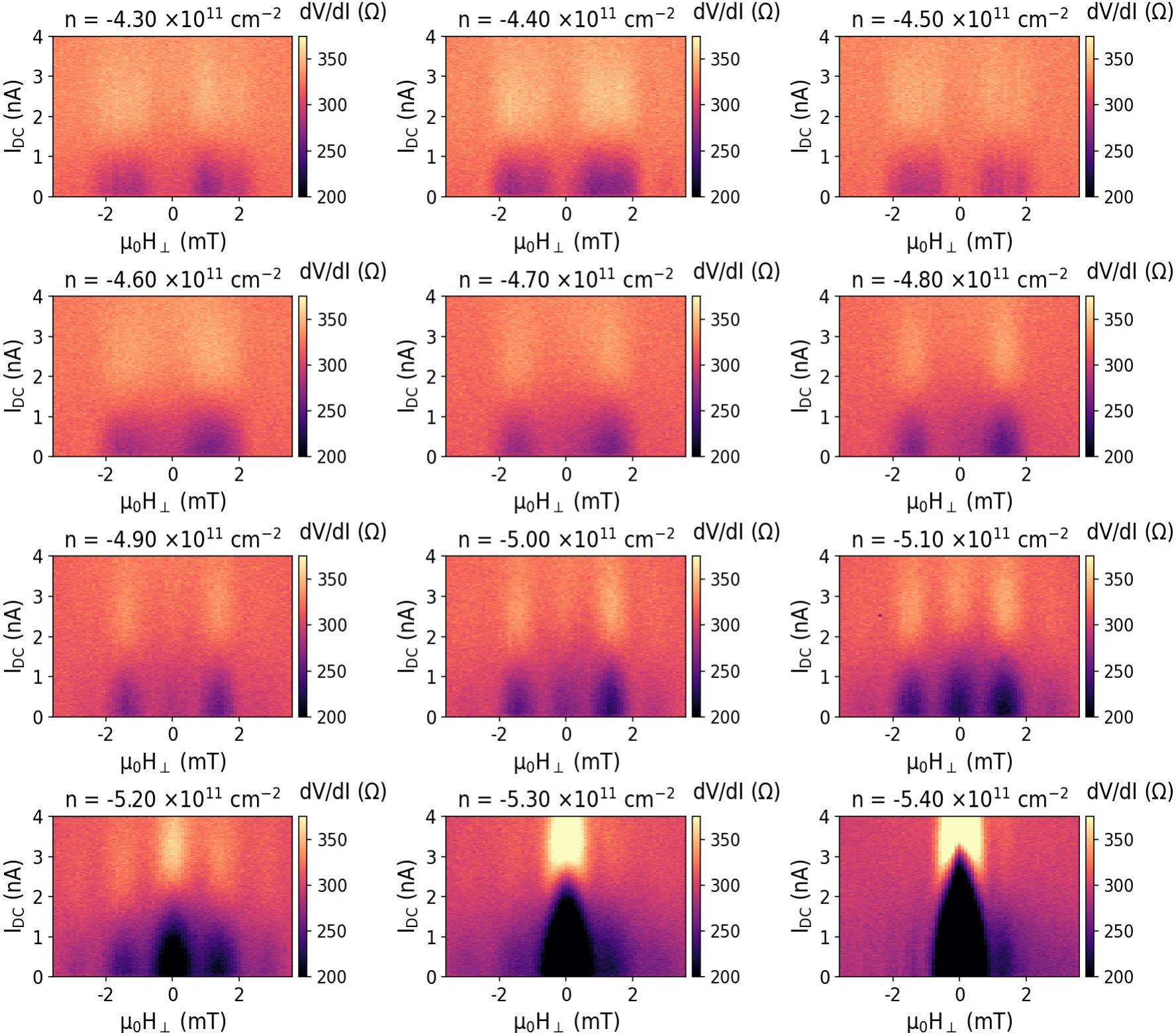}
    \caption{Additional Josephson interference patterns at $D=-1.0$ V/nm.}
    \label{figS3:1P0}
\end{figure}

\begin{figure*}
    \centering
    \includegraphics[width=0.85\linewidth]{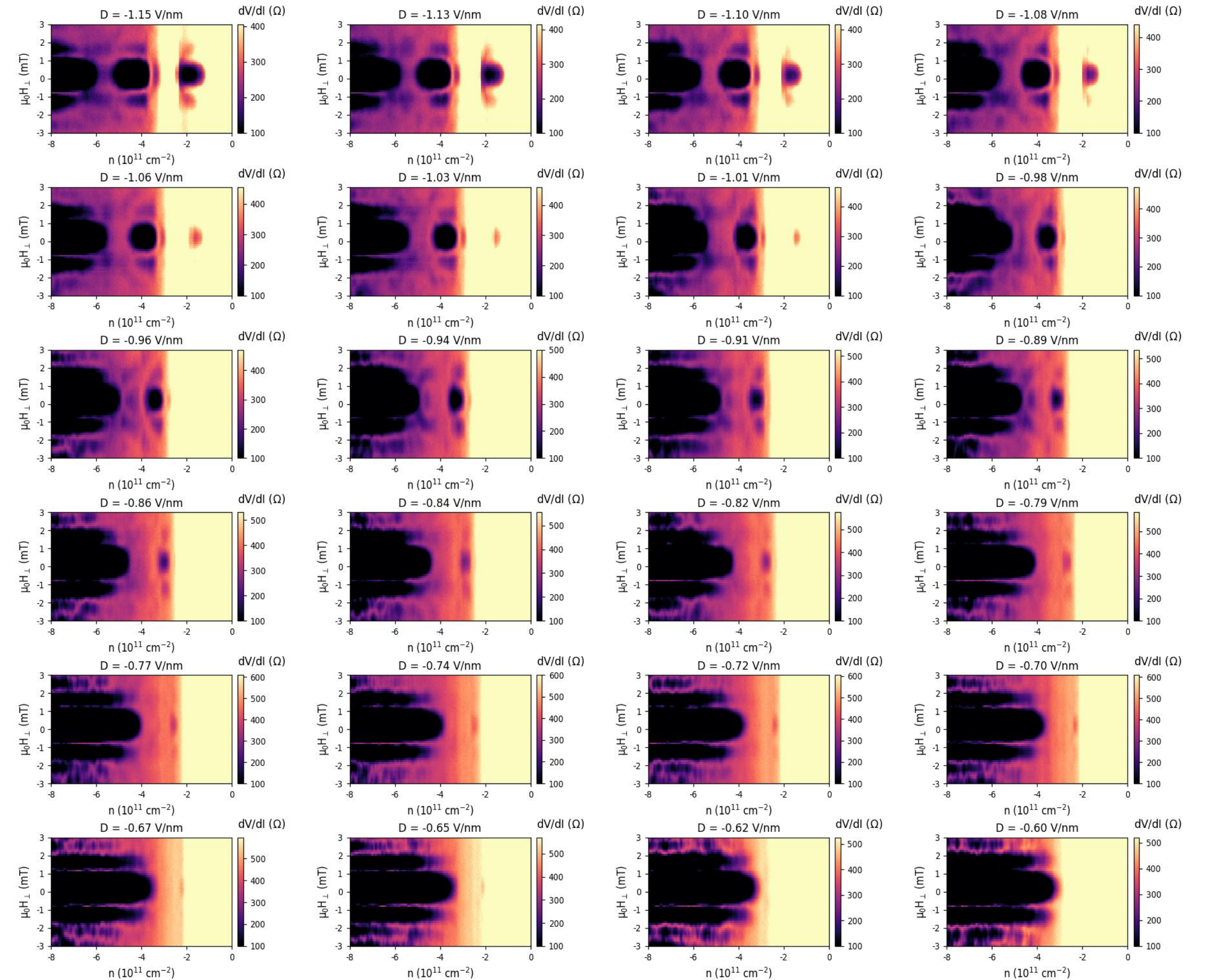}
    \caption{Zero-bias interference patterns as a function of density and out-of-plane field for a selection of fixed values of displacement field.}
    \label{figS4:nBs}
\end{figure*}

In addition to the data presented in the main text, we include other Fraunhofer diffraction patterns spanning the PIP1 state at $D = -1.2$ V/nm in Fig. \ref{figS2:1P2}, and spanning the PIP2 state at $D = -1.0$ V/nm in Fig. \ref{figS3:1P0}. We also plot the evolution of the zero-bias differential resistance as a function of density $n$ and out-of-plane magnetic field $\mu_0 H_\perp$ for an array of $D$ values in Fig. \ref{figS4:nBs}.

\section{Interference in PIP2 phase}

 \begin{figure*}
     \centering
     \includegraphics[width=\linewidth]{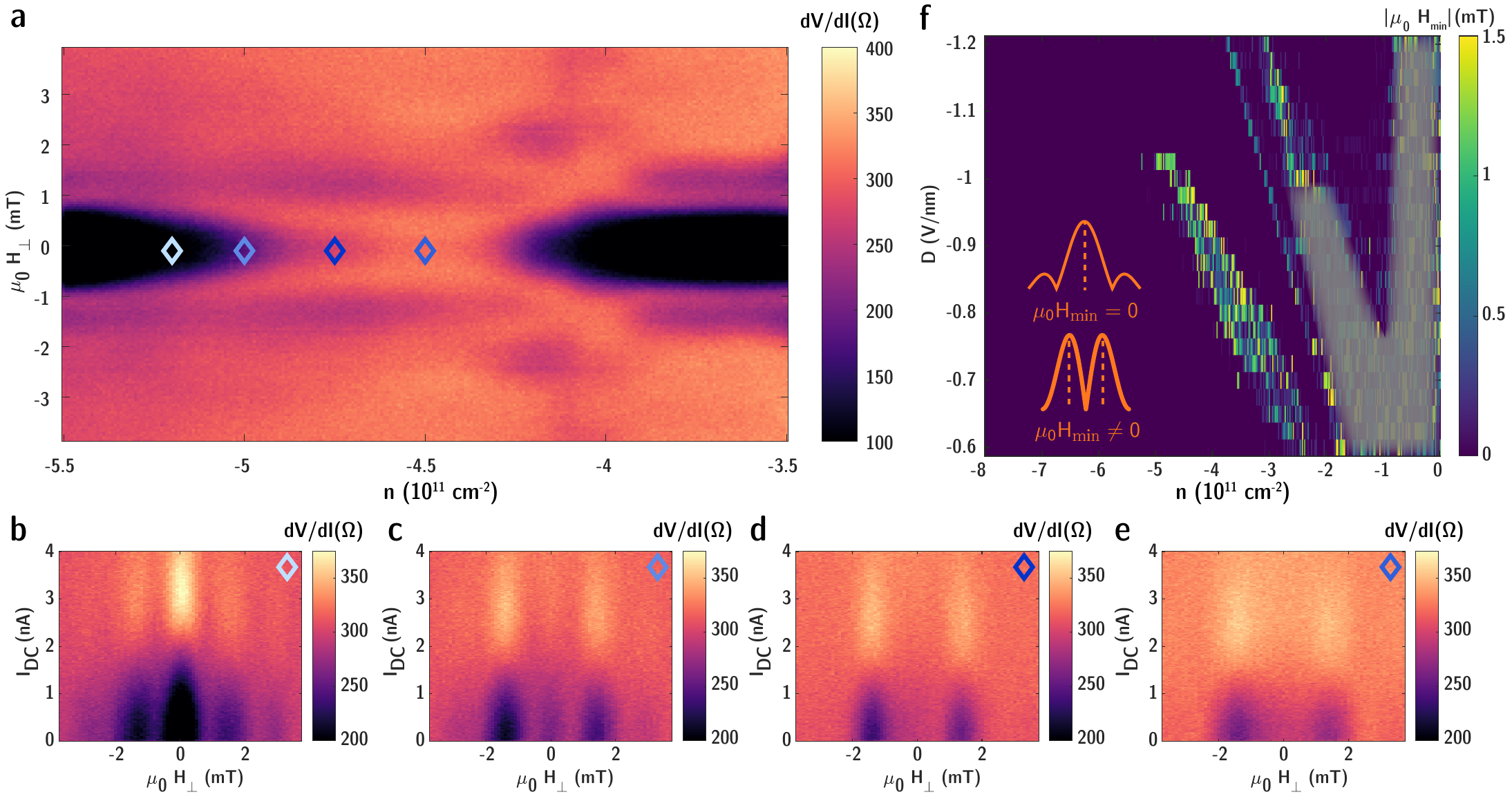}
     \caption{ \textbf{a.} Zero bias differential resistance as a function of density $n$ and out-of-plane magnetic field $\mu_0 H_{\perp}$ at fixed $D=-1.0$ V/nm across PIP2. Colored diamonds mark the densities shown in $\textbf{b-e}$ below. \textbf{b.-e.} Representative interference patterns at densities $n = -4.60,-4.90,-5.10,$ and $-5.30 \times 10^{11}$ cm$^{-2}$. 
 \textbf{f.} Extracted magnetic field $|\mu_0 H_{\min}|$ at which zero-bias resistance is minimum (illustrated in inset) as a function of $n$ and $D$. The grey mask covers resistive regions where there is no measurable supercurrent and the extracted $\mu_0 H_{\text{min}}$ is not meaningful. 
     }
     \label{fig4:PIP2}
 \end{figure*}

Having observed clear $0$-$\pi$ transitions in PIP1, we may also study the PIP2 phase, which previous experiments \cite{blg-sc} suggested is a spin-polarized phase. At fixed $D = -1.0$ V/nm, we again measure the evolution of the interference pattern as we tune into the PIP2 phase, shown in Fig. \ref{fig4:PIP2}a. We again find an anomalous interference pattern, with the full $I_c (\mu_0 H_\perp)$ dependence shown for several densities in panels \ref{fig4:PIP2}b-\ref{fig4:PIP2}e. Notably, although we see the expected lobe-merging feature of a $0$-$\pi$ transition on the edges of the PIP2 state, the interference pattern does not recover to a conventional Fraunhofer pattern in the interior of the state. Rather, the anomalous interference pattern persists over the entire PIP2 state. This is surprising, given that in a conventional $0$-$\pi$ transition the center lobe vanishing is a finely tuned point, whereas here it is generic as the carrier density $n$ is varied. 

To visualize this unexpected ubiquity more clearly, we measure the interference pattern across the $(n,D)$ phase diagram and extract the magnetic field $\mu_0 H_{\text{min}}$ for which the zero-bias resistance is minimal. For a conventional Fraunhofer pattern with a dominant center lobe, this occurs for $\mu_0 H_{\text{min}} = 0$, while for an anomalous pattern with a missing center lobe we have $\mu H_\text{min} \neq 0$, so a finite $\mu_0 H_{\text{min}}$ is a simple diagnostic of an anomalous interference pattern. We plot the extracted value of $\mu_0 H_{\text{min}}$ over the phase diagram in Fig. \ref{fig4:PIP2}f. In the PIP1 state, we see the typical behavior one would expect for a $\pi$ junction: a finite $\mu_0 H_{\text{min}}$ at the edges of the state where the system undergoes a $0$-$\pi$ transition, and a recovery to a conventional pattern with $\mu_0 H_{\text{min}} = 0$ in the interior of the phase where the system is a fully-formed $\pi$ junction. In contrast, we see that the anomalous pattern is actually present over almost the entire PIP2 state, with the pattern never reverting to a conventional Fraunhofer shape. 

This extended anomalous interference pattern in the PIP2 phase is not easily understood within conventional theories of superconductor-ferromagnet hybrid systems, and is explored in further detail in a forthcoming study. The emergence of this highly unconventional behavior in BLG JJs further demonstrates the opportunities to realize new phenomena using this rare realization of superconductivity induced in a ballistic metallic ferromagnet.

\section{Supercurrent distribution from the interference patterns}
Here we describe the details of the Dynes-Fulton analysis of how the current distribution along the interface shown in  Fig.~3c of the main text was obtained.

We consider a junction whose interface lies along $y\in[-L/2,L/2]$ and carries a local supercurrent density $J(y)$ with a sinusoidal current--phase relation. A perpendicular magnetic field that threads a flux $\Phi$ through the junction adds a phase that grows linearly along the interface, so the total supercurrent is
\begin{equation}
    I(\varphi_0,\Phi)=\int_{-L/2}^{L/2} dy\, J(y)\,\sin\!\left(\varphi_0+\frac{2\pi\Phi}{\Phi_0}\frac{y}{L}\right),
\end{equation}
where $\varphi_0$ is the phase difference between the leads. Maximizing over $\varphi_0$ gives the critical current
\begin{equation}
    I_c(\Phi)=\left|F(k)\right|, \quad F(k)=\int_{-L/2}^{L/2} dy\, J(y)\,e^{iky}, \quad k=\frac{2\pi}{L}\frac{\Phi}{\Phi_0}.
\end{equation}
The critical current is therefore the magnitude of the Fourier transform of the current distribution $J(y)$. Dynes--Fulton analysis inverts this relation and reconstructs $J(y)$ from the measured $I_c(\Phi)$. The measurement gives only $|F(k)|$; what is missing is its phase. For a real and symmetric $J(y)$, $F(k)$ is real, so its phase is either $0$ or $\pi$ and can change only where $I_c$ vanishes. The phase then reduces to a sign for each lobe of the pattern.

\begin{figure}[h]
    \centering
\includegraphics[width=\linewidth]{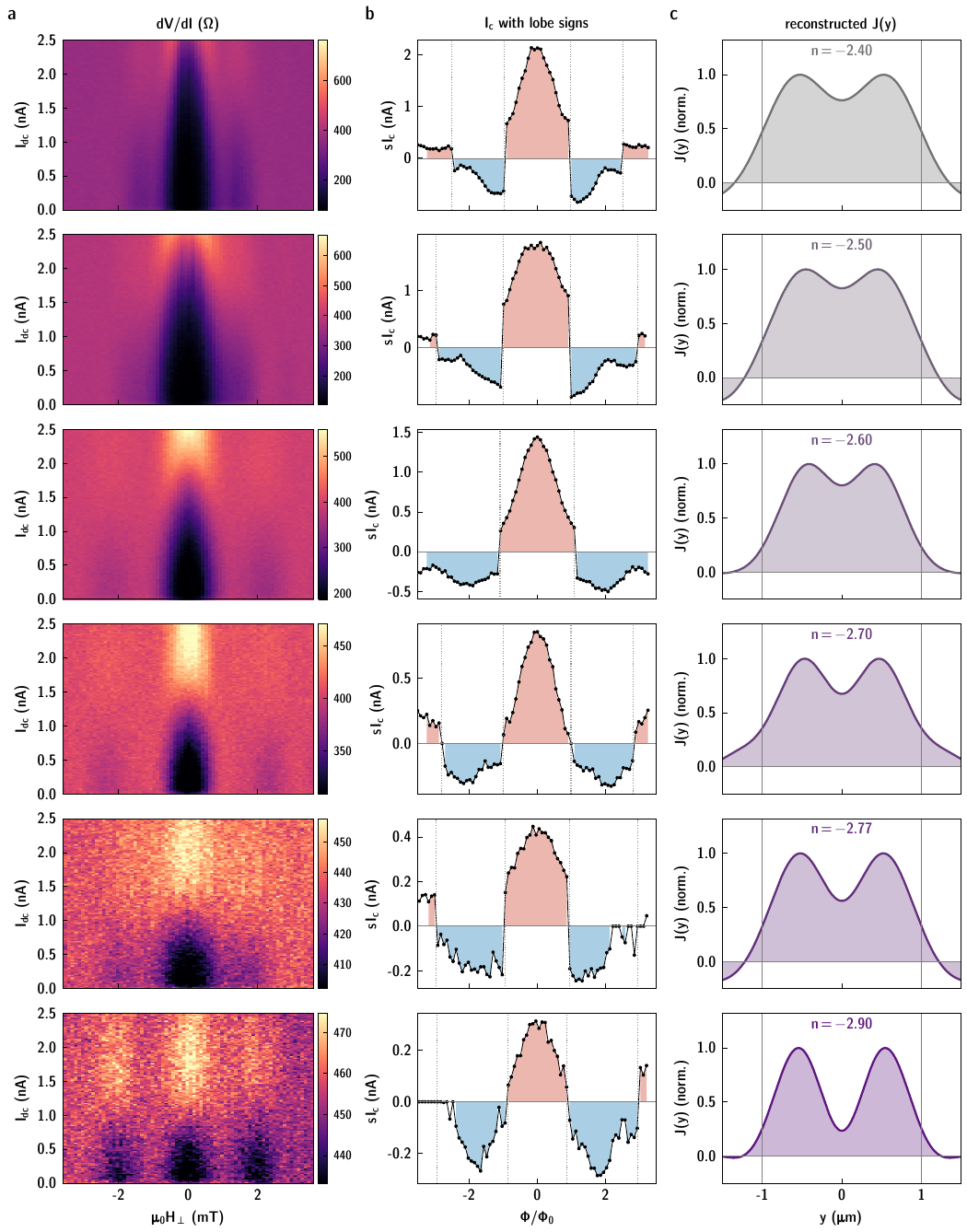}
   \caption{Supercurrent distribution across the IF side, $D=-1.20$~V/nm.
Rows: $n=-2.40$ to $-2.90\times10^{11}$~cm$^{-2}$.
\textbf{a,} $dV/dI$ versus field and bias.
\textbf{b,} Zero-bias Ambegaokar--Halperin $I_c$ with lobe signs (red $+$, blue $-$); dotted lines mark sign changes. This underestimates $I_c$ by $\sim1.6$ without changing its shape.
\textbf{c,} Inverse Fourier transform, grey to purple as in Fig.~3c; vertical lines mark the interface ends.
For $n\geq-2.60$, shoulders near $\pm\Phi_0$ make the central dip depend on the sign placement.}
    \label{fig:scIF}
\end{figure}

The reconstruction thus proceeds in three steps: (i) extract $I_c(B)$ from the zero-bias differential resistance using the Ambegaokar--Halperin theory; (ii) assign a sign to each lobe of $I_c(B)$, changing at each minimum; and (iii) inverse Fourier transform the signed $I_c$ to obtain $J(y)$. This procedure is illustrated in Fig. \ref{fig:scIF} for several locations in the phase diagram, yielding different spatial supercurrent distributions from distinct interference patterns.

\section{Theory for isospin-polarized junctions}

Here we briefly summarize the theoretical calculations used to inform the findings in the main text, while the details of the theory are fully developed in Ref. \onlinecite{theory-paper}. 

\textit{Model --} We consider two conventional $s$-wave superconducting
(SC) leads of length $L$, separated by a ballistic bilayer graphene
(BLG) region of width $W$, and treat superconductivity in the
clean-limit quasiclassical (Eilenberger) formalism \cite{Eilenberger1968,LarkinOvchinnikov1969,qc-3he,qc-mesocopic,eshrig-bc}. Isospin order in the
BLG enters as a normal self-energy, a matrix in spin$\,\otimes\,$valley
space, $\Sigma = \sum_{\mu\nu} h_{\mu\nu}\, \sigma_\mu \rho_\nu$, where
$\sigma_i$ ($\rho_i$) are Pauli matrices in spin (valley) space.
Relevant examples include the two majority flavor spin ferromagnet (S-FM)
$\Sigma = h\,\sigma_3\rho_0$, valley ferromagnet (V-FM)
$\Sigma = h_v\,\rho_3\sigma_0$, and intervalley coherent (IVC) state, and the single majority flavor
$\Sigma = \Delta_{\rm IVC}\,\rho_1\sigma_0$, spin-polarized IVC (SP-IVC)
$\Sigma = h \sigma_3\rho_0 + \Delta_{\text{IVC}} \sigma_0 \rho_1$, and spin-valley ferromagnet
(SV-FM) $\Sigma = h\,\sigma_3\rho_0 + h_v\,\rho_3\sigma_0$.

Because the bulk leads have no valley degree of freedom, a boundary
condition for the valley isospin is required at each SC/BLG interface. For valley-conserving
(atomically smooth) contacts, an injected $s$-wave spin-singlet pair
$(k\!\uparrow, -k\!\downarrow)$ projects onto the intervalley
pairing channel in BLG; fermionic antisymmetry then fixes the induced
pairing matrix to be a spin singlet, valley triplet,
$S = i\sigma_2\rho_1$. An immediate consequence is that a conventional
singlet supercurrent requires occupation of at least two isospin
flavors: a fully polarized single-flavor state cannot absorb an
injected pair, and the supercurrent grows as the minority-flavor
population increases, consistent with the supercurrent pockets observed
on the low-polarization edges of the PIP phases.

\textit{Current-phase relation --} A trajectory crossing the junction at
angle of incidence $\theta$ has time of flight
$\tau_\theta = W/v_F\cos\theta$. Solving the quasiclassical equations
along each trajectory with a phase bias $\phi$ between the leads yields
the current-phase relation $I(\phi) = \sum_n I_n \sin n\phi$, with
harmonics
\begin{equation}
I_n = (-1)^{n+1}\, \frac{4\pi T}{e R_N} \sum_{\varepsilon}
\Big\langle \cos\theta\; \alpha^n\, \tfrac{1}{N_f} \tr \Pi_\theta^n
\Big\rangle_\theta ,
\label{eq:In}
\end{equation}
where $\varepsilon = 2\pi T(n+\tfrac12)$ are Matsubara frequencies,
$\langle\cdots\rangle_\theta$ is an average over trajectories,
$R_N$ is the normal-state (Sharvin) resistance, $N_f = 4$, and
$\alpha = \Delta_0^2\, e^{-2\varepsilon\tau_\theta} /
(\varepsilon+\Omega)^2$ with $\Omega = \sqrt{\varepsilon^2+\Delta_0^2}$
encodes Andreev reflection at the contacts and the thermal suppression
of long paths. All dependence on the isospin order is contained in the
Andreev matrix
\begin{equation}
\Pi_\theta = S\, e^{i\bar\Sigma \tau_\theta} S^\dagger\,
e^{-i\Sigma \tau_\theta},
\qquad \bar\Sigma(k) = \Sigma^\star(-k),
\label{eq:Pi}
\end{equation}
which describes one particle-hole Andreev cycle: a pair injected from
one singlet lead propagates under $\Sigma$, and the Andreev-reflected
hole returns under the conjugate self-energy $\bar\Sigma$.

\textit{Time reversal symmetry ---} Defining the time reversal
operator $\Theta = i\sigma_2\rho_1 K$, with $K$ the complex conjugation operator, and $\Sigma' = \Theta \Sigma \Theta^{-1}$,
the bubble can be written as a product of time-reversed propagation
factors, $\Pi_\theta = e^{i\Sigma'\tau_\theta} e^{-i\Sigma\tau_\theta}$.
Thus, for any time-reversal-invariant order,
$\Pi_\theta = \id$ and the junction response is identical to
that of an unpolarized junction --- e.g.\ pure IVC order is invisible
to the Josephson current. In contrast, time-reversal symmetry breaking
(TRSB) order splits the two members of a time-reversed pair, which
accumulate a relative phase across the junction and $\Pi_\theta$ is
nontrivial. Taking the S-FM as an example, 
$\tfrac14 \tr \Pi_\theta = \cos 2h\tau_\theta = \cos(QW/\cos\theta)$
with pair momentum $Q = 2h/v_F$; in the long-junction, low-temperature
limit the first harmonic is $I_1 \approx I_0 \cos(QW)$, with
$I_0 = E_T/eR_N$ set by the ballistic Thouless energy
$E_T = \pi v_F/2W$.

\textit{Josephson interference.---}An out-of-plane field
$\mathbf{B} = B\hat z$ (in a gauge with $\mathbf{A} = Bx\hat y$) is absorbed into position-dependent phases in the SC leads, so a trajectory with center-of-mass coordinate $y = (y_1+y_2)/2$ acquires the total phase
$\phi(y) = \phi + 2\pi B W_{\rm eff}\, y/\phi_0$, with
$W_{\rm eff} = W + 2\lambda$ accounting for flux focusing over the
penetration depth $\lambda$. The current follows from Eq.~\eqref{eq:In}
with $\phi \to \phi(y)$, and summing over trajectories that
remain within the junction,
$|y| < \tfrac12\max(0,\, L - W|\tan\theta|)$. Since the accumulated
phase $2h\tau_\theta$ grows with path length, large-angle trajectories
become $\pi$-like before head-on ones, broadening the $0$-$\pi$
transition and producing the characteristic ``lobe-merging'' distortion of
the Fraunhofer pattern used in the main text to identify ballistic
$0$-$\pi$ transitions.

We plot the calculated interference pattern, keeping only the first harmonic contribution to the current for the S-IVC state relevant to PIP1 in Fig. 2b of the main text, with parameter values $\Delta_0/E_T = 2$, $L/W = 2.5$, and $T/E_T = 0.1$. We focus on the first harmonic to most clearly illustrate the underlying physics: higher harmonics are weakly present in our measured device, but are generally suppressed due to finite contact transparency.

\section{Symmetry-restricted self-consistent Hartree-Fock for bilayer graphene}
We describe here the self-consistent Hartree-Fock (SCHF) procedure used to assess the candidate symmetry broken orders in BLG and calculate the corresponding Fermi surfaces. The solver is implemented using the methods and model parameters developed in \cite{schf,schf-2}, with some simplifications. 
\begin{figure}[h]
    \centering
\includegraphics[width=0.95\linewidth]{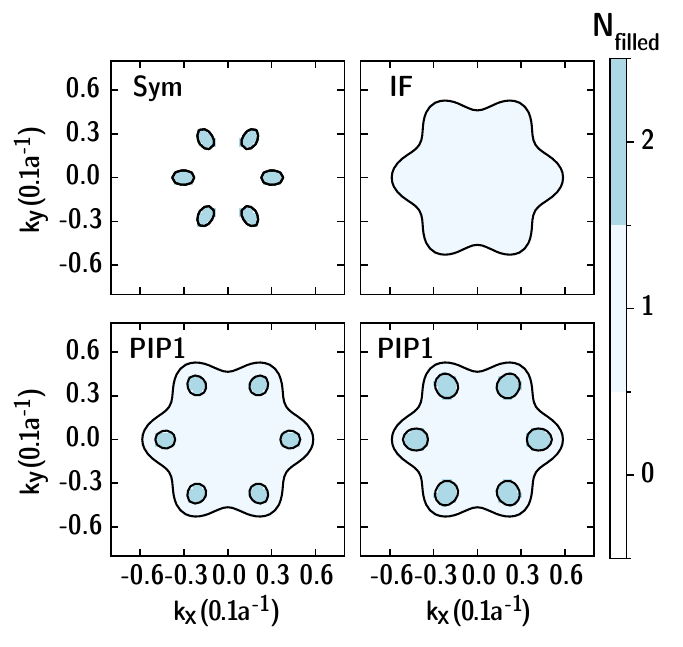}
    \caption{Calculated Fermi surfaces for candidate SP-IVC order parameter, demonstrating evolution across unpolarized, fully polarized (IF), and partially polarized (PIP1) phases. Momentum is measured in units of $a^{-1}$ where $a$ is BLG lattice constant.}
    \label{fig:schf_fs}
\end{figure}

\textit{Single particle Hamiltonian.---}
Starting from two layers of graphene, we focus on the low energy sector where electronic orbitals sit in the vicinity of two valleys $K$ and $K'$ at the Brillouin zone corner and can be labeled by the valley index $\tau=\pm1$:
\[
\mathbf{K}_\tau=\tau\left(\frac{4\pi}{3a},0\right),\qquad a=2.46\,\text{\AA}.
\]
The single particle degrees of freedom now consist of layer/sublattice, spin and valley
\[
\sigma \in \{A_1,B_1,A_2,B_2\}, \ s\in\{\uparrow,\downarrow\}, \ \tau=\pm1.
\]
Let $c_{\tau s \sigma \bk}$ annihilate an electron with valley $\tau$, spin $s$, sublattice $\sigma$, and momentum $\bk$, which is measured relative to the valley, whose crystal momentum has the form: $\bq=\mathbf{K}_\tau+\bk$.
Combining all the low energy degrees of freedom, the local Hilbert space at $\bk$
\begin{equation}
    \H_{\sigma}\otimes H_{s}\otimes H_{\tau}
\end{equation}
has a dimension of 16.
The noninteracting BLG Hamiltonian can be written as
\begin{equation}
\hat H_{\mathrm{sp}}=\sum_{\bk}\sum_{\tau s}\sum_{\sigma\sigma'}
h(\mathbf{K}_\tau+\bk)_{\sigma\sigma'}
c^\dagger_{\tau s \sigma \bk}c_{\tau s \sigma' \bk}.
\end{equation}

For fixed valley and spin, the single-particle Hamiltonian $h(\bq)$ describes the on-site energies of orbitals and their hopping:
\begin{equation}
h(\bq)=
\begin{pmatrix}
u/2 & -\gamma_0 f_{\bq} & \gamma_4 f_{\bq} & \gamma_3 f^\dagger_{\bq} \\
-\gamma_0 f^\dagger_{\bq} & \Delta_0+u/2 & \gamma_1 & \gamma_4 f_{\bq} \\
\gamma_4 f^\dagger_{\bq} & \gamma_1 & \Delta_0-u/2 & -\gamma_0 f_{\bq} \\
\gamma_3 f_{\bq} & \gamma_4 f^\dagger_{\bq} & -\gamma_0 f^\dagger_{\bq} & -u/2
\end{pmatrix},
\label{eq:BLG-h}
\end{equation}
where
\begin{equation}
f_{\bq}=e^{i q_y a/\sqrt{3}}+2e^{-i q_y a/(2\sqrt{3})}\cos\!\left(\frac{q_x a}{2}\right)
\end{equation}
is the graphene form factor.
Here $u$ is the interlayer electrostatic potential difference generated by a perpendicular displacement field $D$, $u=\frac{e d_\perp D}{\epsilon_r^\perp},$ 
where $d_\perp \approx 3.3~\text{\AA}$ is the layer separation and $\epsilon_r^\perp \approx 4.4$ is the effective dielectric constant.
$\Delta_0$ describes the tight-binding on-site asymmetry with a typical value of $\sim 15$ meV, while $\gamma_{0,1,3,4}$ describe intra- and interlayer hoppings.
A typical parameter set is
\[
\gamma_0=2.61~\text{eV},\
\gamma_1=361~\text{meV},\
\gamma_3=283~\text{meV},\
\gamma_4=138~\text{meV}.
\]
\textit{Coulomb Interactions.---}
We consider the experimentally relevant model of electron interactions in the BLG layer encompassed by two gates sitting symmetrically a distance $d$ above/below, and separated by dielectric layer with dielectric constant $\epsilon_r$. This leads to a  gate-screened Coulomb interaction,
\begin{equation}
    V(\bq)=\frac{2\pi}{\epsilon_r}\frac{e^2}{4\pi\epsilon_0 |\bq|}\tanh(|\bq|d).
\end{equation}
In the calculation, we take $d= 30$ nm as a characteristic separation and $\epsilon_r= 20$ after taking into account the effective internal screening.

\textit{Self-consistent solver}
The Hartree-Fock method simplifies the interaction by replacing it with an effective single-particle potential, namely the state-dependent self-energy $\Sigma(\bk)$. The effective Hamiltonian then becomes
\begin{equation}
H_{\mathrm{eff}}(\bk)=H_{\mathrm{sp}}(\bk)+\Sigma(\bk),
\end{equation}
whose eigenvectors $|u_{n\bk}\rangle$ are the single-particle orbitals with energies $E_{n\bk}$ and a corresponding self energy. 
The problem is
solved self-consistently when the self-energy computed from these orbitals
agrees with the self-energy used to construct $H_{\mathrm{eff}}$.

The final state is characterized by how the electron orbitals are occupied, i.e. the one-body density matrix, written as projectors onto the
occupied orbitals. Filling every orbital below the chemical potential $\mu$ gives
\begin{equation}
P(\bk)=\sum_{n:\,E_{n\bk}\le\mu}|{u_{n\bk}}\rangle\langle{u_{n\bk}}|,
\quad
P(\bk)_{\alpha\alpha'}=\langle c^\dagger_{\alpha'\bk}c_{\alpha\bk}\rangle,
\end{equation}
where $\alpha$ is the combined flavor index of layer/sublattice, spin, and valley.

The same construction applied to the non-interacting Hamiltonian, filling the lowest 8 orbitals (in total 16) at every
$\bk$, defines the charge neutral reference $P_0(\bk)$. Measured from charge neutrality, the excess density
\begin{equation}
P_{\mathrm{ex}}(\bk)=P(\bk)-P_0(\bk)
\end{equation}
sources the energy relative to charge neutrality and determines the ground state order.

Starting from an energetically small symmetry-broken seed $\Sigma^0$ that selects a candidate order, one diagonalizes $H_{\mathrm{eff}}$ in each sweep and calculates $P_{\mathrm{ex}}$, which updates the self-energy via:
\begin{equation}
    \Sigma_{\mathrm{new}}(\bk)=-\int \frac{d^2\bk'}{(2\pi)^2}V(\bk-\bk')P_{\mathrm{ex}}(\bk').
\end{equation}
The updated self-energy is then projected onto the chosen spin-valley sector in order to preserve the symmetry-broken order in the solution. Old and new self-energies are then mixed to provide the starting point for the next iteration. The loop repeats until self-consistency of the self-energy is reached.

After convergence, one can evaluate the Hartree-Fock energy 
\begin{equation}
    E=\int \frac{d^2\bk}{(2\pi)^2} \ \tr[(H_{\mathrm{sp}}(\bk)+\frac{1}{2}\Sigma(\bk))P_{\mathrm{ex}}(\bk)],
\end{equation}
which can then be compared across different order parameters in order to determine the ground state order.

Applying this algorithm, we can evaluate the ground state orders at arbitrary density and displacement field. The calculation reproduces the key feature that at high displacement field, BLG undergoes transitions from a symmetric state to IF, and then to PIP1 upon hole doping, as shown in Fig. \ref{fig:schf_fs}. All calculations are performed with a discretized momentum space grid of $\sim 1900$ points.
\bibliography{refs}